\documentclass[11pt]{article}
\usepackage{amsfonts,amssymb,amsmath,amsthm,dsfont,mathrsfs,stmaryrd}
\usepackage{graphicx, color, psfrag,hyperref,xcolor,bbm}
\usepackage{mathrsfs} 
\usepackage{tikz-cd}
\usepackage{comment}
\usepackage{hyperref}
\usepackage[english]{babel}
\allowdisplaybreaks

\usepackage{color}

\newcommand{\ew}{\color{black}}

\numberwithin{table}{section}
\newtheorem{theorem}{Theorem}[section]
\newtheorem{lemma}[theorem]{Lemma}
\newtheorem{corollary}[theorem]{Corollary}
\newtheorem{proposition}[theorem]{Proposition}

\newtheorem{definition}[theorem]{Definition}

\newcommand\blue[1]{\textcolor{blue}{}}

\newcommand{\be}{\begin{equation}}
\newcommand{\ee}{\end{equation}}

\newcommand{\Z}{\mathbb{Z}}
     
\newcommand{\spn}{\operatorname{sp}}

\newcommand{\bbr}{\mathbb R}

\def\Ima{\mathop{\textrm{\rm Im}}\nolimits}            
\def\d{\mathop{}\!\mathrm{d}}               

\begin{document}

\title{{\bf Phase Transition in a Long-Range Ising Model with Competing Interactions}}
 
 \author{Eric O. Endo 
 \ew 
 \footnote{Shanghai Institute for Mathematics and Interdisciplinary Sciences (SIMIS), Shanghai 200433, China
 \newline
 email: ericendo@simis.cn}\\
 Hans Wang \footnote{ NYU-ECNU Institute of Mathematical Sciences at NYU Shanghai, 3663 Zhongshan Road North, Shanghai, 200062, China
 \newline
 email: sw6630@nyu.edu }\\ 
  Lai Zhang \footnote{NYU-ECNU Institute of Mathematical Sciences at NYU Shanghai, 3663 Zhongshan Road North, Shanghai, 200062, China
 \newline
 email: lz3386@nyu.edu }\\ 
  Lenan Zhang \footnote{NYU-ECNU Institute of Mathematical Sciences at NYU Shanghai, 3663 Zhongshan Road North, Shanghai, 200062, China
 \newline
 email:  lz3388@nyu.edu }
 }

\maketitle

{\bf Abstract:} We study the long-range competing interaction Ising model on $\mathbb Z^d$, $d\geq 2$, with pair couplings
$$
K_{xy}=\frac{1}{\lVert x-y\rVert^\alpha}-\lambda\frac{1}{\lVert x-y\rVert^{\alpha'}},
\qquad \alpha'>\alpha>d.
$$
We obtain a formula for an interaction threshold $\lambda_F(\alpha,\alpha',d)>1$ such that, for every $\lambda\in(0,\lambda_F)$, the model undergoes a phase transition at sufficiently low temperatures. We also prove that $\lambda_F(\alpha,\alpha',d)$ is arbitrarily large for suitable values of $\alpha$ and $\alpha'$.

{\footnotesize


}

\section{Introduction}
\addcontentsline{toc}{section}{Introduction}

The Ising model is one of the fundamental models of equilibrium statistical mechanics. It provides a rich mathematical framework for studying collective phenomena such as spontaneous magnetization and phase transitions. The central question is whether, at sufficiently low temperature, the system admits more than one equilibrium state. In the language of Gibbs measures, a phase transition occurs when distinct infinite-volume Gibbs measures coexist.

For the nearest-neighbor ferromagnetic Ising model, the classical mechanism behind the low-temperature phase transition is well understood. In dimension $d=2$, Peierls \cite{Peierls} described a finite region of spins opposing the boundary condition by means of a contour. Creating such a region requires an energy proportional to the size of its boundary. Although the number of possible contours grows exponentially with their size, their Gibbs weights decay exponentially at sufficiently low temperature. The energetic suppression then dominates the entropic growth, implying that large droplets of the unfavorable phase are unlikely. This establishes the persistence of distinct plus and minus phases. 

Correlation inequalities, such as the GKS inequalities, allow phase-transition results for the nearest-neighbor ferromagnetic Ising model to be transferred to models with stronger ferromagnetic interactions. In particular, they imply that the Ising model with long-range interactions $J_{xy}=\|x-y\|^{-\alpha}$ on $\mathbb{Z}^d$ with $\alpha>d$, undergoes a phase transition at sufficiently low temperatures. On the other hand, the construction of contours in the long-range setting becomes substantially more delicate, since the energy associated with a droplet is no longer determined solely by its nearest-neighbor boundary. In particular, a contour may interact with other contours located arbitrarily far away, and the energy is no longer exactly additive over distinct contours. These features preclude a direct application of the classical Peierls contour construction and require a more refined geometric description of contours and their interactions.

A suitable multidimensional contour formalism for ferromagnetic long-range Ising models was developed in \cite{ABEH}. Building on multiscale ideas inspired by \cite{FS}, they introduced a new notion of contours that make it possible to control both sides of the Peierls argument: the energy required to erase a contour and the number of contours of a given size. Their method proves the low-temperature phase transition for ferromagnetic power-law interactions throughout the full summable region $\alpha>d$, improving earlier contour arguments that required larger values of $\alpha$, such as \cite{GGR,Park1,Park2}. The multiscale contour construction was subsequently used in the study of long-range random field Ising models~\cite{ABM,DHM}.

In this paper, we consider the long-range competing interaction Ising model in which two power-law interactions compete. The first interaction is ferromagnetic and decays with exponent $\alpha$, while the second is an antiferromagnetic perturbation, controlled by a parameter $\lambda$, which decays faster with exponent $\alpha' > \alpha > d$. More specifically,
$$
K_{xy}=\frac{1}{\lVert x-y\rVert^\alpha}-\lambda\frac{1}{\lVert x-y\rVert^{\alpha'}}
$$
for every $x\neq y$. The faster decay ensures that the ferromagnetic contribution dominates at sufficiently large distances. At short distances, however, the antiferromagnetic contribution may be stronger. In particular, when $\lambda>1$, some effective pair couplings become negative. The model is then no longer ferromagnetic, even though its long-distance behavior remains dominated by the ferromagnetic term.

To quantify this condition, we introduce a critical interaction ratio, denoted by $\lambda_F=\lambda_F(\alpha,\alpha',d)$. It is defined by taking the infimum, over all finite subsets of the lattice, of the ratio between the total interactions across the corresponding cuts generated by the two decay exponents. Thus, $\lambda_F$ measures how large the antiferromagnetic perturbation can be while the net interaction across every finite cut remains positive, obtaining a phase transition at low temperatures through contour methods developed in~\cite{ABEH,ABM}. One of the principal results of this paper is that $\lambda_F>1$ whenever $\alpha' > \alpha > d$. This is important because it yields a regime with negative short-range couplings: there are values $1 < \lambda < \lambda_F$ for which some individual effective couplings are negative, while the total interaction across every finite region remains strictly positive.

Moreover, we derive an explicit formula for $\lambda_F$ and show that $\lambda_F=\lambda_F(\alpha,\alpha',d)$ can be made arbitrarily large by choosing $\alpha$ and $\alpha'$ sufficiently close to each other and sufficiently close to $d$. This yields two consequences. First, for every $\lambda>1$, there exist $\alpha$ and $\alpha'$ such that the model exhibits a phase transition at sufficiently low temperatures. Second, for every integer $R\ge 1$, there exist $\alpha$, $\alpha'$, and $\lambda$ such that the interaction is antiferromagnetic up to range $R$ and ferromagnetic beyond range $R$, while the model still exhibits a phase transition at sufficiently low temperatures.

The study of Ising models with competing short- and long-range interactions has a substantial literature. Biskup, Chayes, and Kivelson \cite{BCK} considered a nearest-neighbor ferromagnetic interaction competing with a long-range antiferromagnetic interaction decaying as $\|x-y\|_2^{-\alpha}$. They proved absence of spontaneous magnetization for $d<\alpha\leq d+1$, while for $\alpha>d+1$ and $d\geq 2$, ferromagnetic order can occur at sufficiently low temperatures when the short-range interaction is strong enough. Further fundamental contributions to the study of such competing interactions were made by Giuliani, Lebowitz, and Lieb \cite{GLL,GLL2}.

Usuki \cite{Usuki} studied the stability of the nearest-neighbor Ising model under translation-invariant long-range perturbations. He proved that uniqueness of the Gibbs measure at sufficiently high temperatures is preserved under small perturbations, while coexistence of equilibrium states at sufficiently low temperatures is preserved when the perturbations are also spin-flip symmetric. Usuki's decay assumption permits long-range interactions beyond the exponentially decaying setting of the usual Pirogov--Sinai theory.

The paper is organized as follows. Section \ref{sec:def} introduces the long-range Ising model with competing interactions and states our main theorem together with its corollaries. In Section \ref{sec:lambda}, we derive an explicit formula for the critical ratio $\lambda_F$ and prove the corollaries. Section \ref{sec:contours} develops the contour formalism and establishes a low-temperature phase transition throughout the admissible range of the perturbation parameter, thereby completing the proof of the main theorem.

\section{Definitions and the Main Result}\label{sec:def}

For $d\ge 2$, let $\Omega:=\{-1,+1\}^{\mathbb{Z}^d}$ be the \emph{configuration space}. An element $\sigma\in\Omega$ is called a \emph{spin configuration}, and $\sigma_x\in\{-1,+1\}$ denotes the \emph{spin} at the vertex $x\in\mathbb{Z}^d$. We write $\Lambda\Subset\mathbb{Z}^d$ when $\Lambda$ is a finite subset of the lattice.

Given a configuration $\omega\in\Omega$ and $\Lambda \Subset \mathbb{Z}^d$, define the set
$$
\Omega_\Lambda^\omega := \left\{ \sigma\in\Omega: \sigma_x=\omega_x  \text{ for every }x\in\Lambda^c \right\}.
$$
We call $\omega$ a \emph{boundary condition}.

We denote the 1-norm by $\| \cdot \|$. Let $\lambda>0$ and $\alpha' > \alpha > d$ be fixed real numbers. For every distinct $x,y\in \mathbb{Z}^d$, define the \emph{coupling constant} by
$$
K_{xy} =  \frac{1}{\|x - y\|^\alpha} -  \lambda\frac{1}{\|x - y\|^{\alpha'}}.
$$

For each $\Lambda \Subset \mathbb{Z}^d$ and $\omega \in \Omega$, the \textit{Hamiltonian of the long-range competing interaction Ising model} $H_{\Lambda}^\omega: \Omega_\Lambda^\omega \to \mathbb{R}$ is given by
\begin{equation} 
H_{\Lambda}^\omega(\sigma) = - \sum_{\substack{\{x,y\} \subset \Lambda\\ x\neq y}} K_{xy}\sigma_x\sigma_y - \sum_{\substack{x \in \Lambda \\ y \in \Lambda^c}} K_{xy}\sigma_x\omega_y.
\end{equation}

 The \textit{finite volume Gibbs measures} are probability measures on $\Omega$  defined by
\begin{equation*}
\mu_{\beta,\Lambda}^\omega(\sigma) := \frac{e^{-\beta H_{\Lambda}^\omega(\sigma)}}{Z_{\beta,\Lambda}^\omega} \quad \text{if } \sigma\in \Omega^{\omega}_{\Lambda},
\end{equation*}
and $\mu_{\beta,\Lambda}^\omega(\sigma) = 0$ otherwise. Here $\beta > 0$ is the \emph{inverse temperature}, and the normalization factor $Z_{\beta,\Lambda}^\omega$, called the \textit{partition function}, is defined by
\begin{equation*}
Z_{\beta,\Lambda}^\omega := \sum_{\sigma \in \Omega^{\omega}_\Lambda} e^{-\beta H_{\Lambda}^\omega(\sigma)}.
\end{equation*}

The Gibbs measure with $+$-boundary condition (respectively, $-$-boundary condition) is obtained by taking the boundary configuration $\omega$ such that $\omega_x=+1$ (respectively, $\omega_x=-1$) for every $x\in\mathbb{Z}^d$. We say that a sequence of finite subsets $(\Lambda_n)_{n\geq 1}$ \emph{converges to} $\mathbb{Z}^d$ if $\Lambda_n\subseteq\Lambda_{n+1}$ for every $n\geq 1$ and $\cup_{n\ge 1}\Lambda_n = \mathbb{Z}^d$, which is denoted by $\Lambda_n\uparrow \mathbb{Z}^d$. We define the set $\mathscr{G}_\beta$ as the closed convex hull of all thermodynamic limits of finite-volume Gibbs measures:
\begin{equation*}
\mathscr{G}_\beta := \overline{\text{conv}}\left\{\mu_\beta : \mu_\beta = \lim_{n\to \infty} \mu_{\beta,\Lambda_n}^\omega \text{ for some sequence } \Lambda_n\uparrow \mathbb{Z}^d \text{ and }\omega\in \Omega\right\},
\end{equation*}
where the limit is understood in the weak topology. The probability measures in $\mathscr{G}_\beta$ are defined on the $\sigma$-algebra generated by the cylinder sets of $\Omega$. The elements of $\mathscr{G}_\beta$ are called \emph{Gibbs measures}.

We say that the model exhibits \textit{uniqueness at $\beta$} if $|\mathscr{G}_\beta| = 1$, and undergoes a \textit{phase transition at $\beta$} if $|\mathscr{G}_\beta| > 1$.

It is natural to ask for which value of $\lambda$ the model exhibits a phase transition at low temperatures. An observation is that when $\lambda \le 1$, since the coupling constant $K_{xy}\ge 0$ is ferromagnetic, we can apply existing arguments. Our main theorem shows that we can also cover a range of values of $\lambda>1$.

\begin{theorem}\label{thm:main}
Let $d\ge 2$ and $\alpha'>\alpha>d$. There exists a constant $\lambda_F=\lambda_F(\alpha,\alpha',d) > 1$ such that for all $\lambda \in (0,\lambda_F)$, the long-range competing interaction Ising model exhibits a phase transition at sufficiently low temperatures. 
\end{theorem}

The constant $\lambda_F$ is defined as follows. For every nonempty finite set $A\Subset\mathbb{Z}^d$ and every $\alpha>d$, define the interaction across the boundary of $A$ by
\begin{equation}
F_A(\alpha) := \sum_{\substack{x\in A\\ y\in A^c}}   \frac{1}{\|x-y\|^{\alpha}}.
\end{equation}
Moreover, for $\alpha'>\alpha>d$, define
\begin{equation}
   \lambda_F=\lambda_F(\alpha,\alpha',d)
    :=
    \inf_{\substack{A\Subset\mathbb{Z}^d\\ A\neq\varnothing}}
    \frac{F_A(\alpha)}{F_A(\alpha')}.
\end{equation}

The main tool to prove Theorem \ref{thm:main} is an adaptation of \cite{ABEH,ABM}, where we use a contour argument to show that there exist two distinct Gibbs measures at sufficiently low temperatures. More precisely, we prove that, for all sufficiently large $\beta$ and every $\Lambda\Subset\mathbb{Z}^d$,
\be\label{ineq_intro}
\mu^+_{\beta,\Lambda}(\sigma_0=-1)\le c(\beta),
\ee
where $c(\beta)$ is independent of $\Lambda$ and tends to zero as $\beta\to\infty$. For a fixed sequence $(\Lambda_n)_{n\ge 1}$ that converges to $\mathbb{Z}^d$, there exists a subsequence $(\Lambda'_n)_{n\ge 1}$ such that
$$
\mu^+_{\beta} = \lim_{n\to \infty}\mu^+_{\beta,\Lambda'_n} \quad \ \text{and}\quad \mu^-_{\beta} = \lim_{n\to \infty}\mu^-_{\beta,\Lambda'_n}.
$$
Therefore, by \eqref{ineq_intro}, we have $\mu^+_{\beta}\neq \mu^-_{\beta}$ for $\beta$ large enough. The proof of \eqref{ineq_intro} will be presented in Section \ref{sec:contours}.

We derive an explicit formula for $\lambda_F$ in Theorem \ref{thn:formula_lambda}. We say that $x=(x_1,\ldots,x_d)\in \mathbb{Z}^d$ is \emph{even} (resp. \emph{odd}) if the sum of its coordinates $x_1+\ldots+x_d$ is even (resp. odd). Define
$$
\mathcal{O}_d(\alpha) = \sum_{\substack{x\in \mathbb{Z}^d \\ x\text{ is odd}}} \| x\|^{-\alpha}. 
$$
Then
\begin{equation}
\lambda_F=\frac{\mathcal{O}_d(\alpha)}{\mathcal{O}_d(\alpha')}.
\end{equation}
This explicit formula will also allow us to show that $\lambda_F$ can be made arbitrarily large by suitable choices of $\alpha$ and $\alpha'$, as established in Corollary \ref{cor:large_lambda}. As an immediate consequence of the formula above, we obtain the following corollary.

\begin{corollary}\label{cor:any_lambda}
Let $d\ge 2$. For every $\lambda>1$, there exist $\alpha$ and $\alpha'$ with $\alpha'>\alpha>d$ such that the long-range competing interaction Ising model exhibits a phase transition at sufficiently low temperatures.
\end{corollary}

Another consequence is that, for suitable values of $\alpha$, $\alpha'$, and $\lambda$, the interaction is antiferromagnetic at all distances up to $R$ and ferromagnetic at distances larger than~$R$. Moreover, the model exhibits a phase transition at sufficiently low temperatures.

\begin{corollary}\label{cor:any_r}
Let $d\ge 2$. For every integer $R\ge 1$, there exist $\alpha$ and $\alpha'$ with $\alpha'>\alpha>d$ and $\lambda>1$ such that $K_{xy}<0$ for every $x,y\in \mathbb{Z}^d$ with $1\le\|x-y\|\le R$, and $K_{xy}>0$ for every $x,y\in \mathbb{Z}^d$ with $\|x-y\|> R$. Moreover, this long-range competing interaction Ising model exhibits a phase transition at sufficiently low temperatures.
\end{corollary}

The proofs of Corollaries \ref{cor:any_lambda} and \ref{cor:any_r} will be presented in Section \ref{sec:lambda}.

\section[Formula for lambdaF]{Formula for $\lambda_F$}\label{sec:lambda}

In this section, we derive an explicit formula for $\lambda_F$. The proof relies on two standard tools: a discrete Fourier representation of $F_A(\alpha)$ and an integral representation of the power-law interaction. Similar techniques have been used in the study of long-range interactions. In particular, in \cite{GLL,GLL2}, the power-law kernel  is represented using the identity
\begin{equation}\label{gamma}
r^{-p} = \frac{1}{\Gamma(p)}\int_0^{\infty} t^{p-1}e^{-tr}\d t,
\end{equation}
with $r,p>0$, where $\Gamma$ denotes the gamma function,
$$
\Gamma(p) = \int_0^{\infty} x^{p-1}e^{-x}\d x.
$$
Fourier methods also appear in \cite{GLL}, where a Fourier expansion of $|x|^{-p}$ is used to establish reflection positivity, and in the classical work of Aizenman and Fernández \cite{AF}, where long-range reflection-positive Ising interactions are analyzed through their Fourier representation.

Although our application is different than \cite{AF,GLL,GLL2}, these works illustrate the classical role of Fourier analysis in the study of power-law interactions.

For a given function $f\in\ell^1(\mathbb{Z}^d)$, define $\hat{f}:\mathbb{R}^d\to \mathbb{C}$ be the \emph{Fourier transform on $\Z^d$} given by
$$
\hat{f}(\theta) = \sum_{x\in \mathbb{Z}^d}f(x)e^{-ix\cdot \theta},
$$
where $x\cdot y = \sum_{k=1}^d x_ky_k$ denotes the usual dot product. For $\alpha>d$, define $\Psi_{\alpha}:(-\pi,\pi]^d\to \mathbb{R}$ by
$$
 \Psi_{\alpha}(\theta)=\sum_{z \in \mathbb{Z}^d\setminus \{0\}}\| z\|^{-\alpha}(1-\cos(z\cdot \theta)).
$$

For a given set $A\subseteq \mathbb{Z}^d$, let $\mathds{1}_A$ denote the indicator function of $A$, that is, $\mathds{1}_A(x)=1$ if $x\in A$, and $\mathds{1}_A(x)=0$ otherwise.

The next lemma provides an expression for $F_A$ using $\Psi_{\alpha}$.

\begin{lemma}\label{lem:fa}
Let $d\ge 2$ and $\alpha>d$. For every nonempty set $A\Subset \mathbb{Z}^d$,
$$
F_A(\alpha) = \frac{1}{(2\pi)^d}\int_{(-\pi,\pi]^d}  \Psi_{\alpha}(\theta)|\hat{\mathds{1}}_A(\theta)|^2 \d \theta.
$$
\end{lemma}

\begin{proof}
Note that
\begin{align*}
F_A(\alpha) &= \sum_{x\in A}\sum_{y\notin A}\| x-y\|^{-\alpha}\\
&=\frac{1}{2}\sum_{x\in \mathbb{Z}^d}\sum_{\substack{y\in \mathbb{Z}^d \\ y\neq x}}\| x-y\|^{-\alpha} (\mathds{1}_A(y)-\mathds{1}_A(x))^2\\
&=\frac{1}{2}\sum_{z \in \mathbb{Z}^d\setminus \{0\}}\| z\|^{-\alpha} \sum_{x\in \mathbb{Z}^d}(\mathds{1}_A(x+z)-\mathds{1}_A(x))^2.
\end{align*}
Define $f_{A,z}(x)=\mathds{1}_A(x+z)-\mathds{1}_A(x)$. Since, for every $x,y\in \mathbb{Z}^d$,
$$
\frac{1}{(2\pi)^d}\int_{(-\pi,\pi]^d}e^{-i(x-y)\cdot \theta}\d\theta=\mathds{1}_{\{x=y\}},
$$
we have
\begin{align*}
\sum_{x\in \mathbb{Z}^d}f_{A,z}(x)^2 &=
\sum_{x,y\in \mathbb{Z}^d} f_{A,z}(x)f_{A,z}(y)\mathds{1}_{\{x=y\}}\\
&= \sum_{x,y\in \mathbb{Z}^d} f_{A,z}(x)f_{A,z}(y) \frac{1}{(2\pi)^d}\int_{(-\pi,\pi]^d}e^{-i(x-y)\cdot \theta}\d\theta\\
&= \frac{1}{(2\pi)^d}\int_{(-\pi,\pi]^d} \left( \sum_{x\in \mathbb{Z}^d}f_{A,z}(x)e^{-ix\cdot \theta} \right)\left( \sum_{y\in \mathbb{Z}^d}f_{A,z}(y)e^{iy\cdot \theta} \right)\d \theta\\
&= \frac{1}{(2\pi)^d}\int_{(-\pi,\pi]^d} | \hat{f}_{A,z}(\theta)|^2 \d \theta.
\end{align*}

Note that $\hat{f}_{A,z}(\theta)=(e^{iz\cdot \theta}-1)\hat{\mathds{1}}_A(\theta)$, 
thus,
$$
|\hat{f}_{A,z}(\theta)|^2 = 2(1-\cos(z\cdot \theta))|\hat{\mathds{1}}_A(\theta)|^2.
$$
Concluding
\begin{align*}
F_A(\alpha)&=\frac{1}{2}\sum_{z \in \mathbb{Z}^d\setminus \{0\}}\| z\|^{-\alpha} \sum_{x\in \mathbb{Z}^d}f_{A,z}(x)^2\\
&= \frac{1}{2}\sum_{z \in \mathbb{Z}^d\setminus \{0\}}\| z\|^{-\alpha}\frac{1}{(2\pi)^d}\int_{(-\pi,\pi]^d} 2(1-\cos(z\cdot \theta))|\hat{\mathds{1}}_A(\theta)|^2 \d \theta\\
&=\frac{1}{(2\pi)^d}\int_{(-\pi,\pi]^d}  \Psi_{\alpha}(\theta)|\hat{\mathds{1}}_A(\theta)|^2 \d \theta,
\end{align*}
as desired.
\end{proof}

Recall
$$
\mathcal{O}_d(\alpha) = \sum_{\substack{x\in \mathbb{Z}^d \\ x\text{ is odd}}} \| x\|^{-\alpha}. 
$$
The next proposition provides a lower bound for the ratio $\Psi_{\alpha}/\Psi_{\alpha'}$.

\begin{proposition}\label{prop:lowerbound_psi}
Let $d\ge 2$, and let $\alpha$ and $\alpha'$ be such that $\alpha'>\alpha>d$. For every~$\theta \in (-\pi,\pi]^d\setminus\{0\}$,
\begin{equation}\label{ineq:psi}
\frac{\Psi_{\alpha}(\theta)}{\Psi_{\alpha'}(\theta)} \ge \frac{\mathcal{O}_d(\alpha)}{\mathcal{O}_d(\alpha')}.
\end{equation}
\end{proposition}

\begin{proof}
We can express the identity \eqref{gamma} by
$$
r^{-\alpha} = \frac{1}{\Gamma(\alpha)}\int_0^1 t^{r-1}(-\log t)^{\alpha-1}\d t.
$$
Let us rewrite the function $\Psi_{\alpha}$,
\begin{align*}
\Psi_{\alpha}(\theta) &=
\sum_{z \in \mathbb{Z}^d\setminus \{0\}}\| z\|^{-\alpha}(1-\cos(z\cdot \theta))\\
&= \sum_{z \in \mathbb{Z}^d\setminus \{0\}}\left(  \frac{1}{\Gamma(\alpha)}\int_0^1 t^{\| z\|-1}(-\log t)^{\alpha-1}\d t \right)(1-\cos(z\cdot \theta))\\
&=  \frac{1}{\Gamma(\alpha)} \int_0^1 \xi_{\theta}(t)t^{-1}(-\log t)^{\alpha-1}\d t,
\end{align*}
where $\xi_{\theta}:(0,1)\to \bbr$ is defined by
$$
\xi_{\theta}(t) = \sum_{z \in \mathbb{Z}^d\setminus \{0\}} t^{\| z\|}(1-\cos(z\cdot \theta)).
$$

To prove \eqref{ineq:psi}, we are going to show that the ratio $\Psi_{\alpha}/\Psi_{\alpha'}$ is minimized at $\theta^*=(\pi,\ldots,\pi)$. Define a finite, positive measure $\nu$ on $(0,1)$ by
$$
\d \nu(t) = \xi_{\theta^*}(t)t^{-1}(-\log t)^{\alpha'-1}\d t,
$$
the ratio 
$$
h_{\theta}(t) = \frac{\xi_{\theta}(t)}{\xi_{\theta^*}(t)},
$$
and $g(t)=(-\log t)^{\alpha-\alpha'}$. We can then write the ratio $\Psi_{\alpha}/\Psi_{\alpha'}$ as
$$
\frac{\Psi_{\alpha}(\theta)}{\Psi_{\alpha'}(\theta)} = \frac{\Gamma(\alpha')}{\Gamma(\alpha)}\left(\frac{\int_0^1 h_{\theta}(t)g(t) \d \nu(t)}{\int_0^1 h_{\theta}(t)\d \nu(t)}\right).
$$
It is clear that $g$ is an increasing function in $t$. If we prove that $h_{\theta}(t)$ is nondecreasing in $t$, we have
$$
\int_0^1\int_0^1(h_{\theta}(t) - h_{\theta}(s))(g(t)-g(s))\d \nu(t)\d \nu(s)\ge 0,
$$
and since $h_{\theta^*}\equiv 1$, we conclude
$$
\frac{\Psi_{\alpha}(\theta)}{\Psi_{\alpha'}(\theta)}\ge \frac{\Psi_{\alpha}(\theta^*)}{\Psi_{\alpha'}(\theta^*)} = \frac{\mathcal{O}_d(\alpha)}{\mathcal{O}_d(\alpha')},
$$
concluding \eqref{ineq:psi}. The rest of the proof is to show that $h_{\theta}(t)$ is nondecreasing in $t$.

Since, for every $t\in (0,1)$,
$$
\sum_{z \in \mathbb{Z}^d\setminus \{0\}}t^{\| z\|}\sin(z\cdot \theta)=0,
$$
we can express the function $\xi_{\theta}$ by
\begin{align*}
\xi_{\theta}(t) 
= \sum_{z \in \mathbb{Z}^d} t^{\| z\|} -\sum_{z \in \mathbb{Z}^d}t^{\| z\|}e^{i z\cdot \theta}.
\end{align*}
Note that
$$
\sum_{z \in \mathbb{Z}^d}t^{\| z\|}e^{i z\cdot \theta} =\sum_{z \in \mathbb{Z}^d} \prod_{j=1}^d (t^{|z_j|}e^{i z_j\theta_j})=\prod_{j=1}^d \sum_{z_j\in \mathbb{Z}}  (t^{|z_j|}e^{i z_j\theta_j})=\prod_{j=1}^d \frac{1-t^2}{1-2t\cos(\theta_j)+t^2}.
$$
In particular, for $\theta=0$,
$$
\sum_{z \in \mathbb{Z}^d} t^{\| z\|} =\left( \frac{1+t}{1-t} \right)^d.
$$

Define 
$$
a_j =a(\theta_j) = \frac{1-\cos(\theta_j)}{2} \quad \text{and} \quad A=A(t)= \frac{1+t}{1-t}.
$$
Thus,
$$
\xi_{\theta}(t) = A^d\left(1 - \prod_{j=1}^d \frac{1}{1-a_j+a_j A^2}\right).
$$

Since, for every $1\le j\le d$, we have $a(\theta^*_j)=1$ and  $\xi_{\theta^*}(t)  = A^d \left( 1 - A^{-2d}\right)$,
we obtain
$$
h_{\theta}(t) = \frac{1}{1-A^{-2d}} \left(1 - \prod_{j=1}^d \frac{1}{1-a_j+a_j A^2}\right).
$$
Define $y=y(t)=A^2$. Since $A=A(t)$ is increasing in $t\in (0,1)$, it is sufficient to show that the function
\begin{equation}\label{eq:h}
\tilde{h}_{\theta}(y) = \frac{1}{1-y^{-d}} \left(1 - \prod_{j=1}^d \frac{1}{1-a_j+a_j y}\right)
\end{equation}
is nondecreasing in $y>1$.

Let $B_1,\ldots, B_d$ be independent Bernoulli random variables with
$$
\mathbb{P}(B_j=1)=a_j \quad \text{and}\quad \mathbb{P}(B_j=0)=1-a_j.
$$
Let $Y=\sum_{j=1}^d B_j$ and $p_k=\mathbb{P}(Y=k)$ for every $0\le k\le d$. Note that
\begin{equation}\label{eq:expec}
\mathbb{E}[y^Y] = \sum_{k=0}^d p_ky^k = \prod_{j=1}^d (1-a_j+a_j y).
\end{equation}
Substituting \eqref{eq:expec} in \eqref{eq:h},
$$
\tilde{h}_{\theta}(y) = \sum_{k=0}^d w_k(y)\phi_k(y),
$$
where
$$
w_k(y) = \frac{p_ky^k}{\mathbb{E}[y^Y]} \quad \text{and}\quad \phi_k(y)=\frac{1-y^{-k}}{1-y^{-d}}.
$$
It is clear that $\phi_k(y)$ is a nondecreasing function in both $0\le k\le d$ and $y> 1$. Let $K$ be a random variable with distribution given by $\mathbf{P}_y(K=k)=w_k(y)$. Then
\begin{align*}
w'_k(y) 
&= \frac{w_k(y)}{y}\left( k-  \mathbf{E}_y[K]\right).
\end{align*}
Differentiating $\tilde{h}_{\theta}$, we have
\begin{equation}\label{eq:derivative}
\tilde{h}'_{\theta}(y)=
\sum_{k=0}^d w_k(y)\phi'_k(y) + \sum_{k=0}^d w'_k(y)\phi_k(y).
\end{equation}
The first sum in \eqref{eq:derivative} is nonnegative since $\phi_k$ is nondecreasing. The second sum can be written as
\begin{align*}
\sum_{k=0}^d w'_k(y)\phi_k(y) &= 
\sum_{k=0}^d \frac{w_k(y)}{y}\left( k-  \mathbf{E}_y[K]\right) \phi_k(y)\\
&= \frac{1}{y}(\mathbf{E}_y[K\phi_K(y)] - \mathbf{E}_y[K]\mathbf{E}_y[\phi_K(y)])\\
&= \frac{1}{y} \mathbf{Cov}_y[K,\phi_K(y)],
\end{align*}
where $\textbf{Cov}_y$ is the covariance of the distribution $\mathbf{P}_y$. Since $k$ and $\phi_k(y)$ are increasing functions of $k$, the covariance is nonnegative. Therefore, $\tilde{h}_{\theta}$ is nondecreasing.
\end{proof}

\begin{theorem}\label{thn:formula_lambda}
Let $d\ge 2$, and let $\alpha$ and $\alpha'$ such that $\alpha'>\alpha>d$. We have
\begin{equation}\label{formula_lambda}
\lambda_F(\alpha,\alpha',d) = \frac{\mathcal{O}_d(\alpha)}{\mathcal{O}_d(\alpha')}.
\end{equation}
In particular, $\lambda_F(\alpha,\alpha',d)>1$.
\end{theorem}

\begin{proof}
Let $d\ge 2$, and let $\alpha$ and $\alpha'$ such that $\alpha'>\alpha>d$. Let $A\Subset \mathbb{Z}^d$ be a finite nonempty set. By Lemma \ref{lem:fa} and Proposition \ref{prop:lowerbound_psi},
\begin{align}\label{lowerbound_ratio}
\frac{F_A(\alpha)}{F_A(\alpha')} &= \frac{\int_{(-\pi,\pi]^d}  \Psi_{\alpha}(\theta)|\hat{\mathds{1}}_A(\theta)|^2 \d \theta}{\int_{(-\pi,\pi]^d}  \Psi_{\alpha'}(\theta)|\hat{\mathds{1}}_A(\theta)|^2 \d \theta} \nonumber\\ 
&\ge \frac{\int_{(-\pi,\pi]^d}  \frac{\mathcal{O}_d(\alpha)}{\mathcal{O}_d(\alpha')}\Psi_{\alpha'}(\theta)|\hat{\mathds{1}}_A(\theta)|^2 \d \theta}{\int_{(-\pi,\pi]^d}  \Psi_{\alpha'}(\theta)|\hat{\mathds{1}}_A(\theta)|^2 \d \theta} \nonumber\\
&=\frac{\mathcal{O}_d(\alpha)}{\mathcal{O}_d(\alpha')}.
\end{align}

For the reverse bound, let $\llbracket -L,L\rrbracket=\{-L,\ldots,L\}$,
$$
Q_L=\llbracket -L,L\rrbracket^d \quad \text{and}\quad E_L=\{x\in Q_L: x\text{ is even}\}.
$$
We can write $F_{E_L}(\alpha)$ as
\begin{align*}
F_{E_L}(\alpha) 
&=\sum_{z\in \mathbb{Z}^d\setminus\{0\}} \| z\|^{-\alpha}\left|\{x\in E_L: x+z\notin E_L\}\right|,
\end{align*}
Define the set
$$
B_L(z)=\{x\in E_L: x+z\notin E_L\}
$$
and $b_L(z)=|B_L(z)|$. It is clear that, if $z$ is odd, then $b_L(z)=|E_L|$.

Assume that $z$ is even, then
\begin{equation}\label{subsetbl}
B_L(z)
\subseteq \{x\in Q_L:x+z\notin Q_L\}.
\end{equation}
For a fixed $1\le i \le d$, define the set
$$
A_{i,L}(z) = \{x\in Q_L: x_i+z_i\notin \llbracket -L,L\rrbracket\}.
$$
These sets form a covering of the set
$$
\{x\in Q_L:x+z\notin Q_L\} = \bigcup_{i=1}^d A_{i,L}(z).
$$
Note that
\begin{align*}
a_{i,L} :=\left|\{m\in \llbracket -L,L\rrbracket: m+z_i\notin \llbracket -L,L\rrbracket\}\right|
\le |z_i|.
\end{align*}
Moreover, if $x_i$ is such that $x_i+z_i\notin \llbracket -L,L\rrbracket$, each of the remaining $d-1$ coordinates of $x$ has $(2L+1)$ possible values, implying
$$
|A_{i,L}(z)| = a_{i,L}(2L+1)^{d-1}\le |z_i|(2L+1)^{d-1}.
$$
By \eqref{subsetbl}, we have 
\begin{equation}\label{ineqbl}
b_L(z) \le \sum_{i=1}^d |A_{i,L}(z)| \le \sum_{i=1}^d |z_i|(2L+1)^{d-1} = \|z\| (2L+1)^{d-1}.
\end{equation}


The cardinality of $E_L$ is
\begin{equation}\label{eq:el}
|E_L| = \frac{1}{2}\sum_{x\in Q_L}\left(1+(-1)^{\sum_{i=1}^d x_i}\right)
=\frac{1}{2}\left((2L+1)^d+(-1)^{dL}\right).    
\end{equation}

By \eqref{ineqbl} and \eqref{eq:el}, we obtain, for every even $z\neq 0$,
$$
\lim_{L\to \infty}\frac{b_L(z)}{|E_L|} = 0.
$$
Thus, for every $z\neq 0$,
\begin{equation}
\lim_{L\to \infty}\frac{b_L(z)}{|E_L|} =\mathds{1}_{\{z\text{ is odd}\}}.
\end{equation}
By the Dominated Convergence Theorem,
\begin{align*}
\lim_{L\to \infty} \frac{F_{E_L}(\alpha)}{|E_L|} 
= \sum_{z\in \mathbb{Z}^d\setminus \{0\}} \|z\|^{-\alpha}\lim_{L\to \infty}\frac{b_L(z)}{|E_L|}
=\mathcal{O}_d(\alpha).
\end{align*}
Concluding
\begin{equation}\label{limit_el}
\lim_{L\to \infty}\frac{F_{E_L}(\alpha)}{F_{E_L}(\alpha')} = \frac{\mathcal{O}_d(\alpha)}{\mathcal{O}_d(\alpha')}.
\end{equation}
By \eqref{lowerbound_ratio} and \eqref{limit_el}, we conclude \eqref{formula_lambda}.
\end{proof}

With this formula, we can show that the $\lambda_F(\alpha,\alpha',d)$ can be arbitrarily large with some appropriate choices of $\alpha$ and $\alpha'$.

\begin{corollary}\label{cor:large_lambda}
Let $d\ge 2$ and let $k>1$ be a real number. Then
\begin{equation}\label{epsilon}
\lim_{\varepsilon\to 0^+} \lambda_F(d+\varepsilon,d+k\varepsilon,d)=k.
\end{equation}
\end{corollary}

\begin{proof}
Let $d\ge 2$. We first prove the following limit
\begin{equation}
\lim_{s\to 0^+} s\mathcal{O}_d(d+s) = \frac{2^{d-1}}{(d-1)!}.
\end{equation}
Let
$$
N_d(r) = \left|\{z\in \mathbb{Z}^d: \|z\|=r\}\right|
$$
be the number of elements in the boundary of the 1-norm ball in $\mathbb{Z}^d$ centered at the origin with radius $r$. We have
\begin{equation}
\mathcal{O}_d(\alpha) = \sum_{\substack{r\ge 1 \\ r \text{ is odd}}}N_d(r)r^{-\alpha}.
\end{equation}

It is known that
\begin{equation}
N_d(r) = \sum_{j=1}^d 2^j\binom{d}{j}\binom{r-1}{j-1} = \frac{2^d}{(d-1)!}r^{d-1}+ P_d(r),
\end{equation}
where we define $\binom{m}{n}=0$ if $m<n$, and
$$
P_d(r) = \sum_{\ell=0}^{d-2}q_{\ell,d}r^{\ell}
$$
for some $q_{\ell,d}\in \mathbb{R}$. We have
\begin{equation}\label{twosums}
 \mathcal{O}_d(d+s) = \frac{2^d}{(d-1)!}\sum_{\substack{r\ge 1 \\ r \text{ is odd}}} r^{-1-s} + \sum_{\substack{r\ge 1 \\ r \text{ is odd}}}  P_d(r)r^{-d-s}
\end{equation}

For the first sum in \eqref{twosums}, we have
\begin{align*}
\sum_{\substack{r\ge 1 \\ r \text{ is odd}}} r^{-1-s}
&=(1-2^{-1-s})\zeta(1+s),
\end{align*}
where $\zeta$ is the Riemann zeta function.
We know that the following limit holds, 
\begin{equation}
\lim_{s\to 0^+}s\zeta(1+s)=1.
\end{equation}
Thus,
\begin{equation}\label{sum1}
\lim_{s\to 0^+}s\sum_{\substack{r\ge 1 \\ r \text{ is odd}}} r^{-1-s}= \lim_{s\to 0^+}s(1-2^{-1-s})\zeta(1+s) = \frac{1}{2}.
\end{equation}
For the second sum in \eqref{twosums}, define
$$
M=\sum_{\ell=0}^{d-2}|q_{\ell,d}|.
$$
Thus,
\begin{align*}
\left| \sum_{\substack{r\ge 1 \\ r \text{ is odd}}}  P_d(r)r^{-d-s} \right| 
&\le 2M.
\end{align*}
Hence,
\begin{equation}\label{sum2}
\lim_{s\to 0^+}s\sum_{\substack{r\ge 1 \\ r \text{ is odd}}}  P_d(r)r^{-d-s}=0.
\end{equation}
By \eqref{sum1} and \eqref{sum2}, from \eqref{twosums}, we obtain
$$
\lim_{s\to 0^+}s\mathcal{O}_d(d+s) = \frac{2^{d-1}}{(d-1)!}.
$$
To conclude the limit \eqref{epsilon}, we have
\begin{equation}
\lim_{\varepsilon\to 0^+}\frac{\mathcal{O}_d(d+\varepsilon)}{\mathcal{O}_d(d+k\varepsilon)}
= k\lim_{\varepsilon\to 0^+}\frac{\varepsilon\mathcal{O}_d(d+\varepsilon)}{(k\varepsilon
)\mathcal{O}_d(d+k\varepsilon)}
=k,
\end{equation}
as desired.
\end{proof}

We conclude this section by proving Corollaries \ref{cor:any_lambda} and \ref{cor:any_r}, both of which follow from Corollary \ref{cor:large_lambda} and Theorem \ref{thm:main}.

\begin{proof}[Proof of Corollary \ref{cor:any_lambda}]
Let $d\ge 2$ and $\lambda>1$. Choose $\alpha=d+\varepsilon$ and $\alpha'=d+(\lambda+1)\varepsilon$. By Corollary \ref{cor:large_lambda}, for sufficiently small $\varepsilon>0$,
$$
\lambda_F(d+\varepsilon,d+(\lambda+1)\varepsilon,d)>\lambda.
$$
The result follows directly from Theorem \ref{thm:main}.
\end{proof}

\begin{proof}[Proof of Corollary \ref{cor:any_r}]
For a fixed integer $R\ge 1$ and $\varepsilon>0$, define  $\alpha=d+\varepsilon$ and $\alpha'=d+2\varepsilon$. Let
$$
\lambda = \left( R+\frac{1}{2} \right)^{\varepsilon}.
$$
By Corollary \ref{cor:large_lambda}, choose $\varepsilon>0$ sufficiently small so that
$$
\lambda_F(d+\varepsilon,d+2\varepsilon,d)>\frac{3}{2} \quad \text{and} \quad \left( R+\frac{1}{2} \right)^{\varepsilon}<\frac{3}{2}.
$$
We have $\lambda<\lambda_F(d+\varepsilon,d+2\varepsilon,d)$. By Theorem \ref{thm:main}, the model exhibits a phase transition at sufficiently low temperatures. Moreover, since $\alpha'-\alpha=\varepsilon$,
$$
K_{xy}= \|x-y\|^{-\alpha} (1- \lambda \|x-y\|^{-(\alpha'-\alpha)})
\begin{cases}
<0, &\text{ if }\|x-y\|\le R\\
>0, &\text{ if }\|x-y\|> R
\end{cases},
$$
as desired.
\end{proof}

\section{Phase Transition}\label{sec:contours}

We define the contours introduced in~\cite{ABEH,ABM} which are also suitable for the long-range competing interaction Ising model. Throughout this section, fix $q:= \min\{(\alpha-d), 1\}$.

Let $\sigma\in\Omega$ be a configuration. A vertex $x\in\mathbb Z^d$ is called \emph{$+$-correct} (resp., \emph{$-$-correct}) if $\sigma_y=+1$ (resp.,  $\sigma_y=-1$) for every $y\in \mathbb{Z}^d$ such that $\|x-y\|\leq1$. A point which is neither $+$-correct nor $-$-correct is called \emph{incorrect}. The \emph{boundary of $\sigma$} is the set
\[
\partial\sigma := \left\{ x\in\mathbb Z^d: x\text{ is incorrect for }\sigma \right\}.
\]

We will only consider configurations for which $\partial\sigma$ is finite. This is the case for configurations which agree with a constant boundary condition.

For a finite set $A\Subset\mathbb Z^d$, let $A^{(0)}$ denote the unique
unbounded connected component of $A^c$. Define the volume and the interior
of $A$, respectively, by
\[
V(A):=\mathbb Z^d\setminus A^{(0)} \quad \text{and}\quad I(A):=A^c\setminus A^{(0)}.
\]

For two nonempty subsets $A,B\subset\mathbb Z^d$, write the distance from $A$ to $B$ by
\[
d(A,B) = \min\left\{\|x-y\|: x\in A,\ y\in B \right\}.
\]

\begin{definition}
Let $A\Subset\mathbb Z^d$ be a nonempty set. A family $\Gamma(A)$ of nonempty subsets of $A$ is called an \emph{$M$-partition of $A$} if
\begin{enumerate}
\item it is a partition of $A$, namely
\[
A=\bigcup_{\bar\gamma\in\Gamma(A)}\bar\gamma
\]
and distinct elements of $\Gamma(A)$ are disjoint;
\item any two distinct elements $\bar\gamma,\bar\gamma'\in\Gamma(A)$ satisfy
\[
d(\bar\gamma,\bar\gamma')> M \min\left\{ |V(\bar\gamma)|, |V(\bar\gamma')|\right\}^{3/q}.
\]
\end{enumerate}
\end{definition}

Given two partitions $\Gamma$ and $\Gamma'$ of $A$, we say that $\Gamma$ is \emph{finer} than $\Gamma'$, and write $\Gamma\preceq\Gamma'$, if every element of $\Gamma$ is contained in an element of $\Gamma'$. An $M$-partition of $A$ is the \emph{finest} if it is finer than every $M$-partition of $A$. Throughout, we take $\Gamma(A)$ to be the finest $M$-partition of~$A$.

The multiscale argument in~\cite[Proposition~2.4]{ABM} implies that every finite set admits an $M$-partition. Condition 1 decomposes the set of incorrect points into contour supports, while Condition 2 ensures that distinct supports are far apart relative to the size of the regions they enclose. Individual supports need not be connected. The choice of $3/q$ in Condition 2 comes from \cite[Remark~2.3]{ABM}, that is also suitable for our case.

For $A\subseteq\mathbb Z^d$, denote its inner vertex boundary by
\[
\partial_{\mathrm{in}}A
=
\{x\in A : \|x-y\|=1 \text{ for some } y\in A^c\}.
\]
Assume that a configuration $\sigma$ is such that $|\partial \sigma|<\infty$, and let $\bar{\gamma} \in \Gamma(\partial \sigma)$.
Denote by $C_0,C_1,\ldots,C_m$ the nearest-neighbor connected components of $\mathbb Z^d\setminus\bar\gamma$, where $C_0$ is the unique unbounded component. Define the \emph{label function} $\operatorname{lab}_{\bar\gamma}\colon \{C_0,C_1,\ldots,C_m\}\to\{-1,+1\}$ by
\[
\begin{aligned}
\operatorname{lab}_{\bar\gamma}(C_0)
  &= \sigma_x
  &&\text{for any } x\in\partial_{\mathrm{in}}V(\bar\gamma),\\
\operatorname{lab}_{\bar\gamma}(C_k)
  &= \sigma_x
  &&\text{for any } x\in\partial_{\mathrm{in}}V(C_k) \text{ and } 1\le k\le m.
\end{aligned}
\]
Since $\sigma$ is constant on each of the indicated boundaries, these values are independent of the choice of $x$. The value $\operatorname{lab}_{\bar\gamma}(C_0)$ is the \emph{external label} of $\bar\gamma$.

\begin{definition}\label{def:long-range-contour}
The family of contours of $\sigma$ is
\[
\Gamma(\sigma)
:=
\bigl\{
    (\bar\gamma,\operatorname{lab}_{\bar\gamma})
    : \bar\gamma\in\Gamma(\partial\sigma)
\bigr\}.
\]
For $\gamma\in\Gamma(\sigma)$, we write $\operatorname{lab}_\gamma$ for its label function.
The \emph{support} of $\gamma\in \Gamma(\sigma)$ is $\spn(\gamma):=\bar\gamma$, and its \emph{size} is $|\gamma|:=|\spn(\gamma)|$. Its \emph{interior} is $I(\gamma):=I(\spn(\gamma))$, and its \emph{volume} is $V(\gamma):=V(\spn(\gamma))$.
\end{definition}

The interior of a contour is naturally decomposed according to the labels
of its connected components. Define
\[
 I_{\pm}(\gamma) :=  \bigcup_{\substack{1\le j\le m\\  \operatorname{lab}_{\gamma}(C_j)=\pm1}}  C_j.
\]
A contour with external label $+1$ is called a \emph{plus contour}, while a contour with external label $-1$ is called a \emph{minus contour}.

\begin{definition}
A finite collection of contours $\Gamma$ is called \emph{compatible} if there exists a spin configuration $\sigma$ such that $\Gamma(\sigma)=\Gamma$. A contour $\gamma\in\Gamma$ is called \emph{external} if, for every $\gamma'\neq \gamma$ in $\Gamma$, either $V(\gamma')\cap V(\gamma)=\emptyset$ or $V(\gamma')\subset V(\gamma)$.
\end{definition}

For a compatible collection of contours $\Gamma$, set
$$
V(\Gamma):=\bigcup_{\gamma\in\Gamma}V(\gamma).
$$
For each $\Lambda\Subset\mathbb Z^d$ and each contour $\gamma$,
define
\[
    \Omega_{\Lambda}^\mathrm{ext}(\gamma)
    :=
    \bigl\{
        \sigma\in\Omega_\Lambda^+ :
        \gamma\in\Gamma(\sigma)
        \text{ and } \gamma \text{ is external in } \Gamma(\sigma)
    \bigr\}.
\]
Let $\mathcal E_\Lambda^+$ be the set of contours $\gamma$ with
external label $+1$ for which $\Omega_{\Lambda}^\mathrm{ext}(\gamma)\ne\varnothing$ and $I_-(\gamma)\subseteq \Lambda$.
Let $B\subset\mathbb Z^d$ and let $\sigma\in \Omega$ satisfy $|\partial \sigma|<\infty$. Define
\begin{align*}
    \Gamma_{\mathrm{Int}}(\sigma,B)
    &:=
    \left\{
        \gamma'\in\Gamma(\sigma):
        \spn(\gamma')\subseteq B
    \right\},\\
    \Gamma_{\mathrm{Ext}}(\sigma,B)
    &:=
    \left\{
        \gamma'\in\Gamma(\sigma):
        \spn(\gamma')\subseteq B^c
    \right\}.
\end{align*}

The following lemma is the external-contour case of~\cite[Corollary~2.9]{ABM}, which will be useful to estimate the energy bounds of the long-range competing interaction Ising model. Here, $J^{\alpha}_{xy}= \|x-y\|^{-\alpha}$. We record them following our notations.

\begin{lemma}[{\cite[Corollary~2.9]{ABM}}]\label{lemmaABM}
There exists $\kappa_\alpha=\kappa_\alpha(d,\alpha)>0$ such that, for any configuration $\sigma\in \Omega$ with $|\partial \sigma|<\infty$ and $\gamma\in\Gamma(\sigma)$ is an external contour,
\[
    \sum_{\substack{x\in\spn(\gamma)\\
    y\in V(\Gamma(\sigma)\setminus\{\gamma\})}}
    J^{\alpha}_{xy}
    \leq
    \frac{\kappa_\alpha}{M^q}
    F_{\spn(\gamma)}(\alpha),
\]
\[
    \sum_{\substack{x\in I_-(\gamma)\\
    y\in V(\Gamma_{\mathrm{Ext}}
    (\sigma,I_-(\gamma))\setminus\{\gamma\})}}
    J^{\alpha}_{xy}
    \leq
    \frac{\kappa_\alpha}{M^q}
    F_{I_-(\gamma)}(\alpha),
\]
and
\[
    \sum_{\substack{x\in I_-(\gamma)^c\\
    y\in V(\Gamma_{\mathrm{Int}}
    (\sigma,I_-(\gamma)))}}
    J^{\alpha}_{xy}
    \leq
    \frac{\kappa_\alpha}{M}
    F_{I_-(\gamma)}(\alpha).
\]
\end{lemma}

For a given contour $\gamma\in\mathcal E_\Lambda^+$, the \emph{contour-erasing map} $\tau_\gamma:\Omega_{\Lambda}^\mathrm{ext}(\gamma)\to\Omega$ is defined by
\[
    \bigl(\tau_\gamma(\sigma)\bigr)_x
    :=
    \begin{cases}
        \sigma_x,
        &x\in I_+(\gamma)\cup V(\gamma)^c,\\[1mm]
        -\sigma_x,
        &x\in I_-(\gamma),\\[1mm]
        +1,
        &x\in\spn(\gamma).
    \end{cases}
\]



 \begin{proposition}\label{prop:energy_cost} 
Let $d\ge 2$, $\alpha'>\alpha>d$ and $\lambda\in(0,\lambda_F)$. There exists  $M_{0}=M_{0}(\alpha',\alpha,d,\lambda)>0$ such that, for every $M\ge M_{0}$, $\Lambda\Subset\Z^{d}$, contour $\gamma \in \mathcal{E}_\Lambda^+$, and $\sigma\in \Omega_{\Lambda}^\mathrm{ext}(\gamma)$,
\begin{equation}
H_{\Lambda}^{+}(\sigma)
-H_{\Lambda}^{+}\bigl(\tau_{\gamma}(\sigma)\bigr)
\ge \frac{1}{2}\left(1-\frac{\lambda}{\lambda_F}\right)\lvert\gamma\rvert.
\label{eq:main-energy-bound}
\end{equation}
\end{proposition}

\begin{proof}
Set
\begin{equation}
\delta:=1-\frac{\lambda}{\lambda_F}>0.
\label{eq:delta-definition}
\end{equation}
By the definition of $\lambda_F$, for any $A\Subset \Z^d$,
\begin{equation}
\sum_{\substack{x\in A\\y\notin A}}
K_{xy} = 
F_A(\alpha)-\lambda F_A(\alpha') \ge
\left(1-\frac{\lambda}{\lambda_F}\right)F_{A}(\alpha)
=\delta F_{A}(\alpha).
\label{eq:positive-cut-energy}
\end{equation}

Fix $\gamma\in \mathcal{E}_{\Lambda}^{+}$ and $\sigma\in\Omega_{\Lambda}^\mathrm{ext}(\gamma)$.  Define
\[
\spn_{-}(\gamma,\sigma)
:=\{x\in\spn(\gamma):\sigma_{x}=-1\}
\]
and
\begin{equation}
D:=I_{-}(\gamma)\cup\spn_{-}(\gamma,\sigma) \neq \emptyset.
\label{eq:D-definition}
\end{equation}

By the definition of the contour-erasing map $\tau_{\gamma}$, only pairs crossing the cut $(D,D^{c})$ contribute to the energy difference, thus
\begin{equation}
H_{\Lambda}^{+}(\sigma)
-H_{\Lambda}^{+}\bigl(\tau_{\gamma}(\sigma)\bigr)
=-2\sum_{\substack{x\in D\\y\notin D}}
K_{xy}\sigma_{x}\sigma_{y}.
\label{eq:exact-energy-difference}
\end{equation}
Let
\[
\mathcal{B}:=
\{(x,y):x\in D,\ y\notin D,\ \sigma_{x}=\sigma_{y}\}
\]
be the collection of crossing pairs whose spins have the same sign.
Since every other crossing pair has opposite spins,
\begin{equation}\label{eq:energy-with-bad-pairs}
  H_{\Lambda}^{+}(\sigma)-H_{\Lambda}^{+}\bigl(\tau_{\gamma}(\sigma)\bigr)  
  \ge  2\delta F_{D}(\alpha)-4\sum_{(x,y)\in\mathcal{B}}\lvert K_{xy}\rvert.
\end{equation}
Because $J^{\alpha'}_{xy}\le J^{\alpha}_{xy}$, we have $\lvert K_{xy}\rvert \le (1+\lambda)J^{\alpha}_{xy}$, and consequently,
\begin{equation}
H_{\Lambda}^{+}(\sigma)
-H_{\Lambda}^{+}\bigl(\tau_{\gamma}(\sigma)\bigr)
\ge
2\delta F_{D}(\alpha)
-4(1+\lambda)R,
\label{eq:energy-before-contour-estimate}
\end{equation}
where
\[
R:=\sum_{(x,y)\in\mathcal{B}}J^{\alpha}_{xy}.
\]

We next upper bound $R$ by the interaction between distinct contours. Let
$\Gamma=\Gamma(\sigma)$. If $x\in\spn_{-}(\gamma,\sigma)$ and $(x,y)\in\mathcal{B}$,
then $y$ is a minus spin outside $D$, and hence it lies in the volume
of another contour, contributing to $R_{1}$. If $x\in I_{-}(\gamma)$, $\sigma_{x}=-1$, and
$(x,y)\in\mathcal{B}$, then $y$ lies in the volume of a contour
external to $I_{-}(\gamma)$ and $\gamma$, contributing to $R_{2}$. Finally, if
$x\in I_{-}(\gamma)$ and $\sigma_{x}=+1$, then $x$ lies in the volume
of a contour enclosed by $I_{-}(\gamma)$, contributing to $R_{3}$. Thus,
\begin{equation}
R\le R_{1}+R_{2}+R_{3},
\label{eq:R-decomposition}
\end{equation}
where
\begin{align*}
R_{1}
&:=
\sum_{\substack{x\in\spn(\gamma)\\
 y\in V(\Gamma\setminus\{\gamma\})}}
 J^{\alpha}_{xy},
\\
R_{2}
&:=
\sum_{\substack{x\in I_{-}(\gamma)\\
 y\in V(\Gamma_{\mathrm{Ext}}(\sigma,I_{-}(\gamma))
 \setminus\{\gamma\})}}
 J^{\alpha}_{xy},
\\
R_{3}
&:=
\sum_{\substack{x\in I_{-}(\gamma)^{c}\\
 y\in V(\Gamma_{\mathrm{Int}}(\sigma,I_{-}(\gamma)))}}
 J^{\alpha}_{xy}.
\end{align*}

Using $q\le1$ and $M\ge1$, by Lemma \ref{lemmaABM}, there exists a constant $\kappa_{\alpha}=\kappa_{\alpha}(d,\alpha)>0$ such that
\begin{equation}
R\le
\frac{\kappa_{\alpha}}{M^{q}}
\left(
F_{\spn(\gamma)}(\alpha)
+2F_{I_{-}(\gamma)}(\alpha)
\right).
\label{eq:R-first-bound}
\end{equation}

It remains to compare the right-hand side of \eqref{eq:R-first-bound}
with $F_{D}(\alpha)$. Set
\[
C_{\alpha}:=
\sum_{z\in\Z^{d}\setminus\{0\}}
\frac{1}{\lVert z\rVert^{\alpha}}<\infty.
\]
For every finite set $A\Subset\Z^{d}$,
\begin{equation}
F_{A}(\alpha)\le C_{\alpha}\lvert A\rvert.
\label{eq:trivial-cut-bound}
\end{equation}
Moreover, for every $x\in\spn(\gamma)$, there exists a nearest neighbor
$y\in \spn(\gamma)$ with $\sigma_{y}=-\sigma_{x}$. Since one of them is in $D$ and the other is not, $\{x,y\} \in \partial D$. Fix a choice function $\nu: \spn(\gamma)\to \spn(\gamma)$ that assigns each $x$ to one such neighbor $\nu(x)$, and define $ \iota(x) = \{x, \nu (x)\} \in \partial D$, where
$$
\partial D = \{\{x,y\}: x\in D, y\notin D, \| x-y\|=1\}.
$$
Since the preimage under $\iota$ of any edge contains at most two points of $\spn(\gamma)$, it follows that $|\Ima \iota| \ge \frac{1}{2}|\spn(\gamma)|$. Combined with the fact that $|\partial D| \ge |\Ima \iota|$, we get              
\begin{equation}
F_{D}(\alpha)\ge |\partial D|\ge\frac{1}{2}\lvert \spn(\gamma)\rvert.
\label{eq:FD-controls-support}
\end{equation}
It follows from \eqref{eq:trivial-cut-bound} and
\eqref{eq:FD-controls-support} that
\begin{equation}
F_{\spn(\gamma)}(\alpha)
\le C_\alpha|\spn(\gamma)|
\le 2C_{\alpha}F_{D}(\alpha).
\label{eq:Fsp-bound}
\end{equation}

For $F_{I_{-}(\gamma)}(\alpha)$, note that
\begin{align}
F_{I_{-}(\gamma)}(\alpha)
&\le F_{D}(\alpha)+F_{\spn_{-}(\gamma,\sigma)}(\alpha)
\notag\\
&\le F_{D}(\alpha)+C_{\alpha}\lvert\spn(\gamma)\rvert
\notag\\
&\le (1+2C_{\alpha})F_{D}(\alpha).
\label{eq:FI-bound}
\end{align}
Combining \eqref{eq:R-first-bound}, \eqref{eq:Fsp-bound}, and
\eqref{eq:FI-bound}, we get
\begin{equation}
R\le
\frac{\kappa_{\alpha}(2+6C_{\alpha})}{M^{q}}
F_{D}(\alpha).
\label{eq:R-final-bound}
\end{equation}
Substituting \eqref{eq:R-final-bound} into
\eqref{eq:energy-before-contour-estimate} gives
\begin{align}
H_{\Lambda}^{+}(\sigma)
-H_{\Lambda}^{+}\bigl(\tau_{\gamma}(\sigma)\bigr)
\ge
\left(
2\delta
-
\frac{4(1+\lambda)\kappa_{\alpha}(2+6C_{\alpha})}{M^{q}}
\right)
F_{D}(\alpha).
\label{eq:almost-final}
\end{align}
Choose $M_{0}$ sufficiently large so that
$\frac{4(1+\lambda)\kappa_{\alpha}(2+6C_{\alpha})}{M_{0}^{q}}\le\delta$.
Then, for every $M\ge M_{0}$, 
\[
H_{\Lambda}^{+}(\sigma)
-H_{\Lambda}^{+}\bigl(\tau_{\gamma}(\sigma)\bigr)
\ge
\delta F_{D}(\alpha)
\ge
\frac{\delta}{2}\lvert\spn(\gamma)\rvert
=
\frac{\delta}{2}\lvert\gamma\rvert.
\]
Hence \eqref{eq:main-energy-bound} holds.
\end{proof}

For $n\ge 1$, let $\mathcal C_0(n)$ be the set of all plus contours
$\gamma$ in $\mathbb Z^d$ such that $|\gamma|=n$ and $0\in V(\gamma)$. The counting estimate of~\cite[Corollary~3.29]{ABM} gives the following bound on $|\mathcal C_0(n)|$.

\begin{proposition}[{\cite[Corollary~3.29]{ABM}}]\label{lem:contour_entropy}
There exists a constant $c_2>0$ such that $|\mathcal{C}_0(n)|\le e^{c_2n}$ for all $n\ge 1$.
\end{proposition}

The proof of the next theorem follows the same approach as that of Theorem 4.1 in \cite{ABM}. For completeness, we provide the proof using our notation.

\begin{theorem}\label{prop:peierls_bound}
Let $d \ge 2$, $\alpha' > \alpha > d$, and $\lambda \in (0, \lambda_F)$. There exists $\beta_0=\beta_0(\alpha,\alpha',d,\lambda)>0$ such that, for every $\beta > \beta_0$ and $\Lambda \Subset \mathbb{Z}^d$,
\begin{equation}
\mu_{\beta,\Lambda}^+(\sigma_0 = -1) \le c(\beta),
\end{equation}
where $c(\beta)$ is independent of $\Lambda$ and tends to zero as $\beta\to \infty$.
\end{theorem}

\begin{proof}
Let $\Lambda \Subset \mathbb{Z}^d$, and let $\gamma \in \mathcal{E}_{\Lambda}^+$ be a fixed plus contour. The probability that $\gamma$ is external in $\Gamma(\sigma)$ is given by
\begin{equation}
\mu_{\beta,\Lambda}^+(\Omega_{\Lambda}^\mathrm{ext}(\gamma)) = \frac{1}{Z_{\beta,\Lambda}^+} \sum_{\sigma \in \Omega_{\Lambda}^\mathrm{ext}(\gamma)} e^{-\beta H_{\Lambda}^+(\sigma)}.
\end{equation}

By Proposition~\ref{prop:energy_cost} with $c_1=\frac{1}{2}\left(1-\frac{\lambda}{\lambda_F}\right)$, 
\begin{equation}\label{energy}
\sum_{\sigma \in \Omega_{\Lambda}^\mathrm{ext}(\gamma)} e^{-\beta H_{\Lambda}^+(\sigma)} \le e^{-\beta c_1 |\gamma|} \sum_{\sigma \in \Omega_{\Lambda}^\mathrm{ext}(\gamma)} e^{-\beta H_{\Lambda}^+(\tau_{\gamma}(\sigma))}.
\end{equation}


For fixed $\eta\in\Omega_\Lambda^+$, every preimage
$\sigma\in\Omega_\Lambda^{\mathrm{ext}}(\gamma)$ satisfying
$\tau_\gamma(\sigma)=\eta$ is uniquely determined outside
$\spn(\gamma)$. Hence there are at most $2^{|\gamma|}$ such
preimages, and
\[
\begin{aligned}
\sum_{\sigma\in\Omega_\Lambda^{\mathrm{ext}}(\gamma)}
    e^{-\beta H_\Lambda^+(\tau_\gamma(\sigma))}
&=
\sum_{\eta\in\Omega_\Lambda^+}
    \bigl|\{\sigma\in\Omega_\Lambda^{\mathrm{ext}}(\gamma):
             \tau_\gamma(\sigma)=\eta\}\bigr|
    e^{-\beta H_\Lambda^+(\eta)} \\
&\le 2^{|\gamma|} Z_{\beta,\Lambda}^+.
\end{aligned}
\]
Combining this bound with the energy estimate gives
\begin{equation}\label{eq:contour_prob_bound}
\mu_{\beta,\Lambda}^+
    \bigl(\Omega_\Lambda^{\mathrm{ext}}(\gamma)\bigr)
\le e^{(\log 2-\beta c_1)|\gamma|}.    
\end{equation}


Next, observe that if $\sigma_0 = -1$, then the origin must belong to $V(\gamma)$ for at least one external contour $\gamma \in \Gamma(\sigma)$. Grouping contours by their support size, we obtain the set inclusion
\begin{equation}
\{\sigma_0 = -1\} \subseteq \bigcup_{n \ge 1} \bigcup_{\gamma \in \mathcal{C}_0(n)} \Omega_\Lambda^{\mathrm{ext}}(\gamma).
\end{equation}
Applying the union bound, \eqref{eq:contour_prob_bound}, and Proposition~\ref{lem:contour_entropy}, imply, for sufficiently large $\beta$,
\begin{equation}
\begin{aligned}
\mu_{\beta,\Lambda}^+(\sigma_0 = -1) &\le \sum_{n \ge 1} \sum_{\gamma \in \mathcal{C}_0(n)} \mu_{\beta,\Lambda}^+(\Omega_\Lambda^{\mathrm{ext}}(\gamma)) \\
&\le \sum_{n \ge 1} |\mathcal{C}_0(n)| e^{(\ln 2 - \beta c_1) n} \\
&\le \sum_{n \ge 1} e^{(c_2 + \ln 2 - \beta c_1) n}\\
&:= c(\beta),
\end{aligned}
\end{equation}
and $c(\beta)\to 0$ when $\beta\to \infty$, completing the proof.
\end{proof}

{\bf Acknowledgements:} We gratefully acknowledge the NYU Shanghai Dean's Undergraduate Research Fund for providing us with the opportunity to undertake an in-depth mathematical research project. We acknowledge the support of NYU-ECNU Institute of Mathematical Sciences at NYU Shanghai. This work was supported by the Shanghai Institute for Mathematics and
Interdisciplinary Sciences (SIMIS) under the Startup Research Fund (Grant No.
2302-SRFP-2026-0074).

{\bf AI:} ChatGPT (GPT-5.6 and GPT-6, OpenAI) was used to assist in developing the proofs in Section~\ref{sec:lambda}, but was not used to develop proofs in any other section. All AI-assisted material was subsequently reviewed, independently verified, corrected, substantially rewritten, and expanded by the authors. During the final stages of manuscript preparation, ChatGPT was also used to proofread selected passages and to identify potential issues. All issues identified in this manner were independently verified and, where necessary, corrected by the authors. The authors take full responsibility for the correctness and content of the manuscript.

\end{document}